\documentclass[letterpaper, 10 pt, conference]{ieeeconf}

\usepackage[top=1in, bottom=1in, left=0.75in, right=0.75in]{geometry}
\usepackage{caption}
\usepackage{cite}
\usepackage{amsmath,amssymb,amsfonts}
\usepackage{algorithmic}
\usepackage{graphicx}
\usepackage{textcomp}
\def\BibTeX{{\rm B\kern-.05em{\sc i\kern-.025em b}\kern-.08em
    T\kern-.1667em\lower.7ex\hbox{E}\kern-.125emX}}

\usepackage[utf8]{inputenc}
\usepackage{graphicx}               
\usepackage{amsmath,amssymb}
\usepackage[table,xcdraw]{xcolor}
\usepackage{listings}
\usepackage{xspace}
\usepackage{soul}
\usepackage{float}
\usepackage{booktabs}
\usepackage{wrapfig}
\usepackage{multirow}

\usepackage{chngcntr}
\counterwithin{table}{subsection}
\usepackage{float}

\DeclareMathSymbol{\shortminus}{\mathbin}{AMSa}{"39}

\IEEEoverridecommandlockouts 
\title{\LARGE \bf
Leveraging Overlapping State Estimates to Isolate Sensor Faults Given Coalitions of Sensors From a Heterogeneous Group
}

\author{Jaden Mecham, Floris van Breugel
\thanks{This work was partially supported by NSF (NSF-EFRI-BRAID-2318081).}
\thanks{J. Mecham is a graduate student in Mechanical Engineering at the University of Nevada, Reno, USA
        {(email: \tt\footnotesize jadenmecham@unr.edu}).}%
\thanks{F. van Breugel is a faculty member of Mechanical Engineering at the University of Nevada, Reno, USA
        {(email: \tt\footnotesize fvanbreugel@unr.edu}).}%
}

\begin{document}
\maketitle
\thispagestyle{empty}
\pagestyle{empty}

\begin{abstract}
Reliable Unmanned Aerial Vehicles (UAVs) are essential for applications like search and rescue, environmental surveillance, and military operations. However, UAVs are vulnerable to sensor failures or interference. Traditionally, sensor failures are detected and mitigated by carrying redundant (duplicate) sensors, incurring undesired weight, increasing cost, and reducing performance. 
Reliably detecting and isolating sensor faults from a heterogeneous collection of unique sensors remains an area of active investigation. We present a method for isolating faulty sensors in UAVs using limited heterogeneous sensor sets by comparing partially overlapping sensors to check for agreement. We achieve this by projecting multiple coalitions---combinations of measurements---through a dynamics model into state space, yielding an ensemble of state estimates. Each retained estimate is then projected back into measurement space individually, giving a per-sensor score normalized by the uncertainty the filter reports for its own prediction. Across $360$ simulated scenarios spanning six fault classes, including multiplicative, additive, drift, noise, and outage faults, the faulty sensor is correctly identified in $72\%$ of cases with 5 sensors, rising to $81\%$ with ten sensors. Applied to real systems, this framework could enable UAVs to remain robust to sensor faults with fewer sensors, lowering the cost and providing savings in Size, Weight, and Power (SWAP).

\end{abstract}

\vspace{10pt}

\normalsize{}
\vspace{10pt}

\section{Introduction} \label{sec:introduction}

The use of Unmanned Aerial Vehicles (UAVs) has greatly expanded from government and military to civilian applications since they can be outfitted with a variety of sensors and actuators \cite{fourlas_survey_2021}. However, UAVs are subject to strict Size, Weight, and Power (SWAP) constraints that limit the number and quality of sensors that can be carried onboard. This is particularly true in military contexts, where there is growing interest in \textit{attritable} UAVs, which are low cost, semi-expendable platforms designed to operate affordably in high-threat environments \cite{rand_attritable}. Therefore, there is economic pressure to reduce the number of sensors required onboard. But onboard sensors are prone to faults when exposed to extreme temperatures, vibration and electromagnetic interference \cite{guo_fault_2018}, and to conditions such as icing \cite{bekhiti_adaptive_2025} or hazardous chemical environments \cite{doshmanziari_gas_2020}. Detecting faults with few sensors is a challenge shared across UAVs \cite{vitanov_fault_2014}\cite{drak_sensor_2015}, Unmanned Underwater Vehicles (UUVs) \cite{wang_active_2020}\cite{wang_adaptive_2024}, and autonomous surface vehicles \cite{wang_state_2025}.

We consider the problem of isolating a faulty sensor on a vehicle that has a small, heterogeneous sensor suite and operates under strict size, weight, and power (SWaP) constraints. We require that no sensor is duplicated, meaning a fault cannot be isolated by comparing two of the same measurement. Within these constraints, we aim to isolate faults given the following conditions. First, it must be agnostic to the type of fault. An unknown fault should be isolated without ever knowing how that fault might impact measurements. Thus, we need an approach that does not rely on previous fault data. Second, it must be agnostic to the number of sensors, isolating faults as new sensors are added to the system without requiring updates to the underlying algorithm. Third, it must be agnostic to the trajectory. The approach should not require reference measurements taken along a predetermined trajectory. Fourth, it should not rely on full state observability, isolating faults even when some states are not observable over the full time period. Addressing these requirements via an analytical approach would be hard, if not impossible, so our aim here is to develop an empirical approach. As such, although we aim to build a generalizable algorithm, its performance cannot be assured across all possible systems or configurations. 

Identifying that a fault exists can be done by calculating the scalar valued normalized innovation squared, which provides a normalized quantification of how different measurements are compared to what they are expected to be. Identifying precisely which sensor is faulty is more challenging, and a variety of methods for this challenge, termed Fault Detection and Isolation (FDI), have been developed \cite{patton_advances_nodate}.

One group of FDI methods is model-based, and identifies sensory faults by creating analytical redundancy relations (ARRs), an established framework where sensor outputs are connected to one another through a mathematical model of the system rather than through duplicate hardware \cite{chow_analytical_1984}. ARRs can be derived from system constraints \cite{lunze_method_2017}, and have been extended using bond graphs to handle additive and multiplicative faults in some nonlinear electromechanical systems \cite{yu_fault_2018}. They can also be augmented to increase the number of faults that can be isolated \cite{termeche_augmented_2018}. However, many ARR methods are purely analytical and cannot utilize data driven sensor models. Furthermore, anytime a new sensor is added, new ARR must be derived. 

Another class of model-based methods employs observers and filters to estimate system states and generate residuals that indicate faults. These include banks of unscented $H\infty$ filters for robust estimation in non-Gaussian noise \cite{vitanov_fault_2014}, Proportional-Multiple-Integral filters for UAV sensor FDI requiring no aerodynamic model \cite{guo_fault_2018}, adaptive weighted fusion combined with Cubature Kalman Filters \cite{qin_sensor_2021}, and observer banks built on learned system dynamics \cite{chen_rapid_2022}. The same residual logic guides hardware redundant setups, where residuals are computed across multiple sensors measuring the same quantity \cite{shi_research_2019}, including robotic systems using nonlinear adaptive observers and adaptive Kalman filters \cite{hasan_model-based_2023}\cite{escobar-jimenez_sensor_2025}. A common drawback
is that these methods address one or a few specific sensors and systems, or assume prior knowledge of what a faulty signal might look like.

Beyond model-based approaches, data-driven methods offer an alternative. Supervised approaches encode system state history to detect sensor and actuator
errors in real time \cite{banerjee_real-time_2021}, unsupervised methods identify anomalies without requiring labeled fault data \cite{khan_unsupervised_2019}, and knowledge-based approaches such as expert systems and deep belief networks perform well but require extensive prior knowledge of both healthy behavior and potential faults \cite{yu_knowledge_2020}\cite{nan_real-time_2008}. Hybrid methods combine model-based and data-driven strategies \cite{slimani_fusion_2018} but can inherit the limitations of both. Deep learning approaches are also difficult to interpret,
offering little account of why a fault was detected. Most of these methods, model-based and data-driven alike, assume full state observability; ours treats observability explicitly and operates where only part of the state can be observed.

\begin{figure}[h] 
\centering
\includegraphics[width=0.48\textwidth]{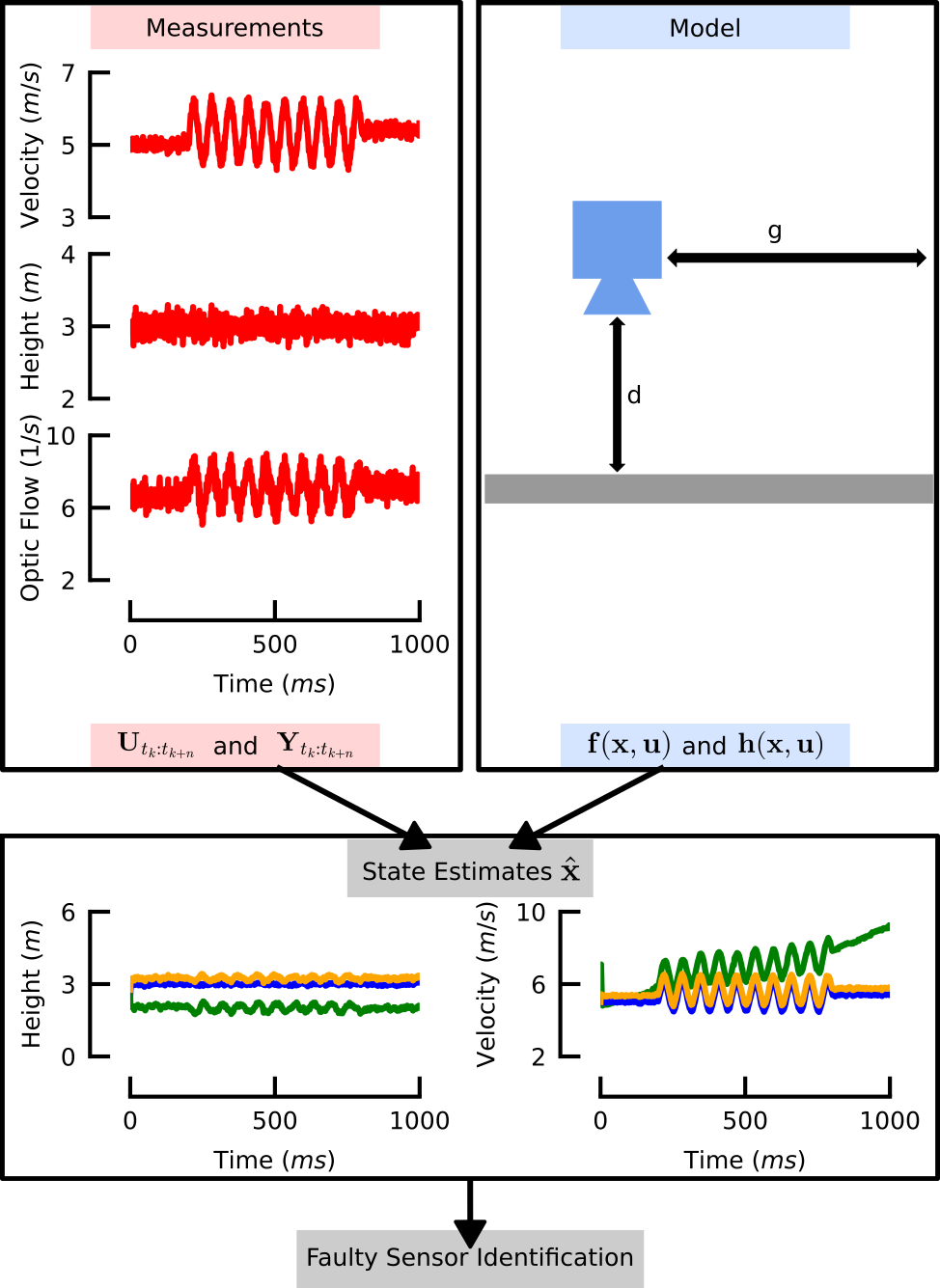}
\caption{The general motivation and approach behind our fault detection framework, in this case illustrated for a simple system consisting of a single camera moving at constant altitude. Given a small set of distinct sensors (with unknown ground truths), and a dynamics model that relates the sensors to one another and the control inputs, the framework uses agreement across sensors to identify the faulty sensor.}
\label{fig:mono_cam}
\end{figure}

In this work, we propose a framework for sensor fault isolation that requires neither duplicate sensors nor prior knowledge of what a fault looks like, and applies to any number of sensors. It creates redundancy in state space, by estimating the state from many overlapping subsets of the available sensors to build a distribution of consensus estimates, and then projects those estimates back into measurement space to isolate the fault. Here we distinguish \textit{measurement space}, the space of raw sensor outputs $\mathbf{y}$, from \textit{state space}, the space of the physical vehicle state $\mathbf{x}$; Figure \ref{fig:mono_cam} illustrates the approach on a minimal example. Section \ref{sec:setup} describes the system model and problem formulation, Section \ref{sec:analysis} the steps of the framework, and Sections \ref{sec:results} and \ref{sec:discussion} the results and directions for future work.

\section{System Model and Problem Formulation}\label{sec:setup}
Although our approach should generalize to any dynamical system, we develop it using a concrete system model of a simulated quadcopter operating at a fixed altitude. Furthermore, we only test cases where a single sensor is faulty and this pipeline assumes that one sensor at most is faulty. We consider the vehicle navigating only in the $xy$ plane in an environment with ambient wind. The state vector $\mathbf{x}\in\mathbb{R}^8$ captures the vehicle's translational velocity, heading, altitude, and the environmental wind:

\begin{equation}\label{state_vec}
    \mathbf{x}=\left[\begin{array}{llllllll}
    d & v_\parallel & v_\perp & \psi & w_x & w_y & \dot{w}_x & \dot{w}_y
    \end{array}\right]^{\top}
\end{equation}

\noindent where $d$ is the altitude, $v_{||}$ and $v_{\bot}$ are the body-frame velocities, $\psi$ is the heading angle relative to the global-frame, $w_x$ and $w_y$ are the global-frame wind velocity components, and $\dot{w}_x$, $\dot{w}_y$ are their time derivatives. The control input $\mathbf{u}\in\mathbb{R}^3$ consists of commanded body-frame accelerations in the horizontal plane and a yaw rate:

\begin{equation}\label{control}
    \mathbf{u}=\left[\begin{array}{lll}
    u_{||} & u_{\bot} & u_\psi
    \end{array}\right]^{\top}
\end{equation}

\noindent Only the velocities and heading angle $\psi$ are actively controlled, and the altitude $d$ remains constant throughout our analysis. The continuous-time dynamics are:

\begin{equation}\label{dynamics}\small
    \dot{\mathbf{x}}=\mathbf{f}(\mathbf{x},\mathbf{u})=\left[\begin{array}{c}
    \dot{d} \\
    \dot{v}_\parallel \\
    \dot{v}_\perp \\
    \dot{\psi} \\
    \dot{w}_x \\
    \dot{w}_y \\
    \ddot{w}_x \\
    \ddot{w}_y
    \end{array}\right]=\left[\begin{array}{c}
    0 \\
    u_x+u_\psi v_\perp \\
    u_y-u_\psi v_\parallel \\
    u_\psi \\
    \dot{w}_x \\
    \dot{w}_y \\
    0 \\
    0
    \end{array}\right].
\end{equation}

\noindent The coupling terms $u_\psi v_y$ and $-u_\psi v_x$ in the velocity dynamics arise from the rotation of the body frame during yaw maneuvers, and introduce nonlinearity into the system. The wind acceleration terms $\ddot{w}_x$ and $\ddot{w}_y$ are set to zero, modeling constant velocity wind.

\subsection{Measurement Model}

We begin our analysis with a suite of five scalar measurements: a compass providing heading angle $\psi$, an optic flow sensor providing scaled velocity in the two body frame directions $(r_{||}, r_{\bot})$, and an apparent airflow sensor in the body frame providing a measure of the apparent wind experienced by the quadcopter (ignoring propeller splash) $(a_{||}, a_{\bot})$. In later sections we expand the measurement repertoire to include additional sensors. The full nonlinear measurement function for the five measurements is:

\begingroup
\small
\begin{align}\label{measurements}
    \mathbf{h}(\mathbf{x}, \mathbf{u}) &=
    \left[\begin{array}{c}
    \psi\\
    r_{||}\\
    r_{\bot}\\
    a_{||}\\
    a_{\bot}
    \end{array}\right] \nonumber \\
    &=
    \left[\begin{array}{c}
    \psi \\
    v_\parallel \cdot d^{-1} \\
    v_\perp \cdot d^{-1} \\
    v_\parallel-\sqrt{w_x^2+w_y^2} \cos \left(\psi-\operatorname{atan2}\left(w_y, w_x\right)\right) \\
    v_\perp+\sqrt{w_x^2+w_y^2} \sin \left(\psi-\operatorname{atan2}\left(w_y, w_x\right)\right)
    \end{array}\right].
\end{align}
\endgroup

\noindent The optic flow measurements $r_{||}$ and $r_{\bot}$ encode the speed of the visual field as perceived by a downward facing camera. They are proportional to velocity and inversely scaled by altitude, making them an indirect but informative velocity signal when $z$ can be estimated. The apparent wind measurements $a_{||}$ and $a_{\bot}$ capture the wind velocity experienced in the vehicle's body frame, combining inertial velocity and the magnitude and direction of the ambient wind field. Each sensor thus encodes a distinct function of the state, and no two sensors measure the same quantity directly. 

\subsection{Fault Modes}

We consider six classes of sensor faults that can corrupt an individual measurement channel at any time. Since the measurements use different units, we express the fault magnitude as a dimensionless multiple $m$ of a per-sensor \emph{reference scale} $\gamma_j$, defined as the root mean square of sensor $j$'s fault free measurement over the trajectory:
\begin{itemize}
    \item \textbf{Gain fault:} The measurement is scaled by a factor $\alpha \neq 1$, such that the corrupted output is $\tilde{y} = \alpha y$. We
    test a small and large case, $\alpha = 5$ or $50$.
    \item \textbf{Offset fault:} A constant offset is added to the measurement, $\tilde{y} = y + m\gamma_j$. We test a small and large case, $m = 0.25$ or $2.5$.
    \item \textbf{Drift fault:} An additive ramp grows linearly over the trajectory, $\tilde{y}(t) = y(t) + m\gamma_j\,t/T$, reaching $m\gamma_j$ at
    the final time, with $m = 2.5$. 
    \item \textbf{Noise fault:} The sensor's noise standard deviation is raised from its nominal value $\sigma = 0.1$ to a faulted value $\sigma_{f,j} = m\gamma_j$, with $m = 0.5$, so that every faulted channel is degraded to the same signal to noise ratio.
    \item \textbf{Stuck:} The sensor is frozen at its first value and holds it for the remainder of the timeseries, simulating a failed update.
    \item \textbf{Dropout:} The sensor's signal is zero for the whole timeseries, simulating a disconnected sensor.
\end{itemize}

\noindent In all cases, at most one sensor is assumed to be faulty at any given time. We also assume that the identity of the faulty sensor is unknown to the framework.

\subsection{Problem Statement}

Let $\mathcal{S} = \{s_1, s_2, \ldots, s_m\}$ denote the full set of $m$ available sensors, and let $\mathbf{y}_k \in \mathbb{R}^m$ be the vector of measurements collected at discrete time step $k$. We assume:

\begin{enumerate}
    \item The system dynamics model $\mathbf{f}(\mathbf{x}, \mathbf{u})$ is known, and the nominal measurement dynamics $\mathbf{h}(\mathbf{x}, \mathbf{u})$ are known.
    \item Process noise is additive and Gaussian: $\mathbf{w}_k \sim \mathcal{N}(\mathbf{0}, \mathbf{Q})$.
    \item Measurement noise on healthy sensors is additive and Gaussian: $\mathbf{v}_k \sim \mathcal{N}(\mathbf{0}, \mathbf{R})$.
    \item The ground-truth state $\mathbf{x}$ is not directly observable.
\end{enumerate}

\noindent Given these assumptions, the objective is to identify which (if any) sensor $s_i \in \mathcal{S}$ is faulty using only the available measurements and the known dynamics model, without relying on hardware redundancy. The proposed framework addresses this by generating state estimates from all unique sensor subsets, evaluating their mutual agreement in state space, and using that agreement to project back into measurement space to identify the faulty sensor.

\section{Analysis}\label{sec:analysis} 
\begin{figure}[H]
\centering
\includegraphics[width=0.48\textwidth]{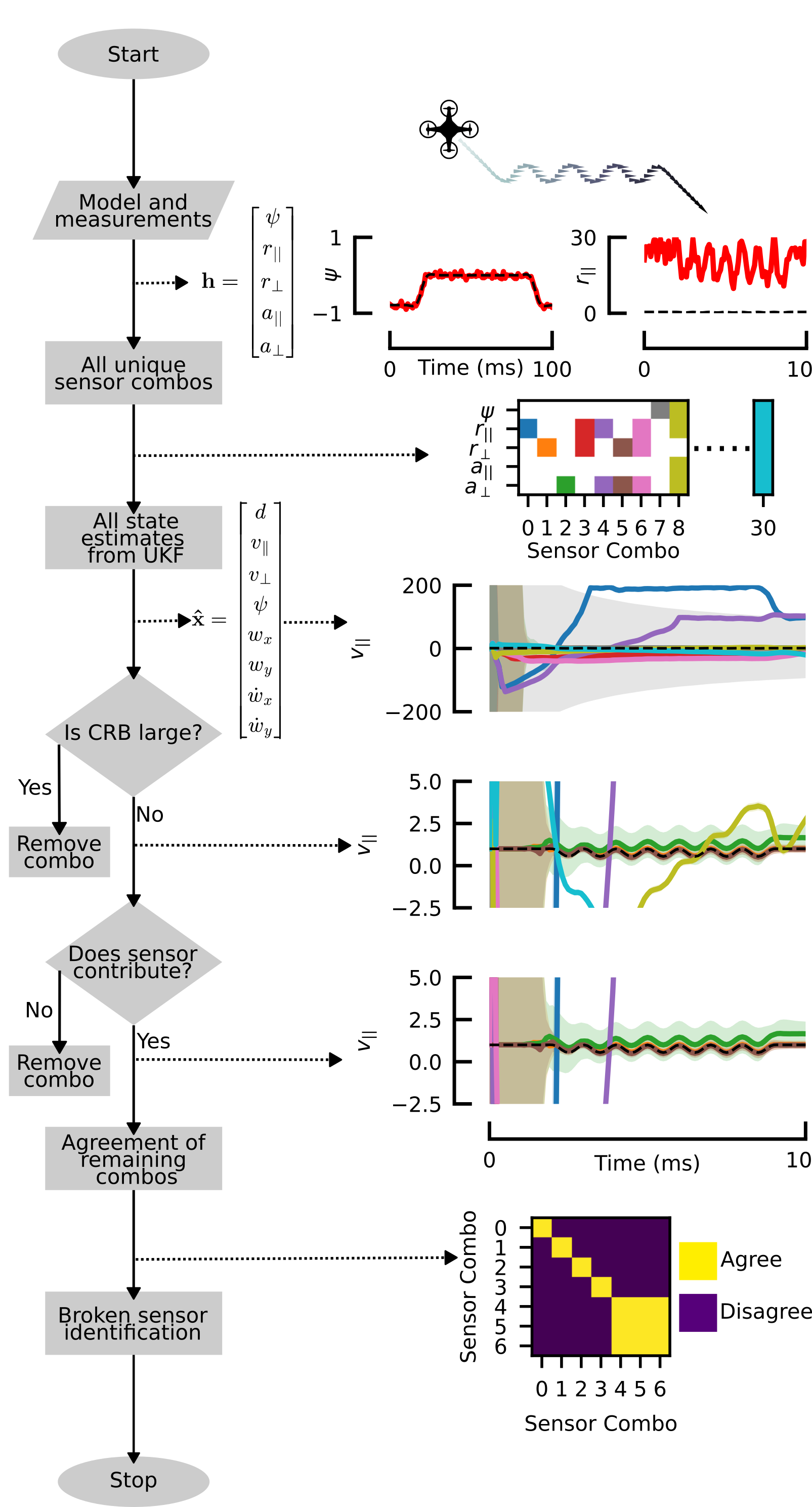}
\caption{Flowchart of framework analysis. From model and measurements, measured values are in red and the true values are black dotted lines. In the unique sensor combinations table, each combination is given it's own color. The colors in the table correspond to the colors of the lines in the 3 state estimate plots below. On those plots, the shaded regions represent the Cramér--Rao bound and it is large in some cases, and very small in others. The sensor agreement matrix on the bottom represents if state estimates agree with each other or not.}
\label{fig:flowchart}
\end{figure}

This section gives an overview of the analysis framework for going from a set of sensor measurements and a system dynamics model to identifying the faulty sensor in the system, following the visual flow in Figure \ref{fig:flowchart}.

\subsection{Unique Sensor Coalitions}
Given the full set of available measurements and a model of the system, the first step is to enumerate every unique combination of sensors, which we refer to as a coalition. These coalitions form the foundation by which redundancy in state space is created. Rather than relying only on estimates from individual sensors or the full sensor set, we compute an estimate for every coalition. This is done because an estimate using the full sensor set only offers a single estimate with nothing to compare to, while many individual sensors cannot observe the full state. Considering all coalitions creates a large group of estimates where members can partially overlap with each other in what sensors they contain. A faulty sensor can corrupt the coalitions it is a part of, leaving the rest healthy, allowing the faulty sensor to be identified.

\subsection{State Estimation}

For each sensor coalition, an Unscented Kalman Filter (UKF) is used to produce a state estimate. This process is repeated for every unique sensor coalition identified in the previous step, which results 31 estimates for all 8 state variables in this particular system with five measurements. We use a UKF because both our dynamics and measurement models have nonlinearities, and for small sensor subsets these nonlinearities made the estimation sufficiently challenging that a simpler EKF underperformed the UKF. 

\subsection{Removing Unobservable Cases}
Not all sensor coalitions provide sufficient information to estimate all state variables. To determine when a given coalition of sensors is capable of providing an accurate estimate for each individual state, we compute the posterior Cramér--Rao bound at each time step. The Cramér--Rao bound is computed from the Fisher information matrix given by the iterative equation \cite{tichavsky1998,boyacioglu_duality_2025}:

\begin{multline}\label{burak}\small
    F_{\uparrow k+2}^{\mathbf{x}_{k+1}}=-Q_k^{-1} \Phi_{k+1, k}\left(F_{\uparrow k+1}^{\mathbf{x}_k}+\Phi_{k+1, k}^{\top} Q_k^{-1} \Phi_{k+1, k}\right)^{-1} \\
    \Phi_{k+1, k}^{\top} Q_k^{-1}+Q_k^{-1}+C_{k+1}^{\top} R_{k+1}^{-1} C_{k+1}
\end{multline}

\noindent where $Q_k$ is the process noise covariance, $\Phi_{k+1,k}$ is the state transition matrix (a linearization of $\mathbf{f}$), $C_{k+1}$ is the measurement matrix (a linearization of $\mathbf{h}$), and $R_{k+1}$ is the measurement noise covariance. To obtain the Cramér--Rao bound for partially observable coalitions or time periods, we find the ``Chernoff" inverse of $F$, that is $(F+\lambda I)^{-1}$) \cite{cellini_discovering_2025} and look at the diagonal. We used $\lambda=10^{-6}$. For each state $x_i$, sensor coalitions that yield a large Cramér--Rao bound (i.e. the value of $F^{-1}_{i,i}$ is larger than a predetermined threshold of 50) are considered unobservable and are removed from further analysis. 

\subsection{Removing Non-Contributing Sensors}
Among the remaining sensor coalitions, some sensors may not meaningfully contribute to estimating certain state variables. The contribution of each sensor to each state is evaluated using an empirical Jacobian of the state estimates $\mathbf{\hat{x}}$ with respect to the measurements $\mathbf{y}$. For each sensor, one at a time, we perturb the entire sensor time series by either positive $\epsilon$ ($\mathbf{Y}^{j+}$) or negative $\epsilon$ ($\mathbf{Y}^{j-}$), and evaluate the state estimate over time (through the Kalman filter) for both cases, yielding $\mathbf{\hat{X}}^{j+}$ and $\mathbf{\hat{X}}^{j-}$. Then, for each individual state ($\mathbf{\hat{X}}_i$), we find the mean difference between the perturbed estimates and divide by twice the perturbation amount:

\begin{equation}
    \frac{\partial x_i}{\partial y_j} = \frac{E[\mathbf{\hat{X}}^{j+}_i - \mathbf{\hat{X}}^{j-}_i]}{2\epsilon},
\end{equation}
where $E[\bullet]$ denotes the expected value, or mean. Repeating this process for each state $x_i$, and then for each sensor $y_j$, yields a single matrix with rows corresponding to measurements and columns corresponding to state estimates. Although similar in structure to the observability matrix, a key difference is that we evaluate the sensitivity of the state \textit{estimates} to small changes in the measurements through the Kalman filter. 
Sensors whose corresponding Jacobian entries fall below a small threshold are considered non-contributing and are removed. This step is important because a sensor coalition with and without a non-contributing sensor will produce effectively identical state estimates, introducing redundant comparisons that add no diagnostic value.

\begin{figure}[ht] 
\centering
\includegraphics[width=0.48\textwidth]{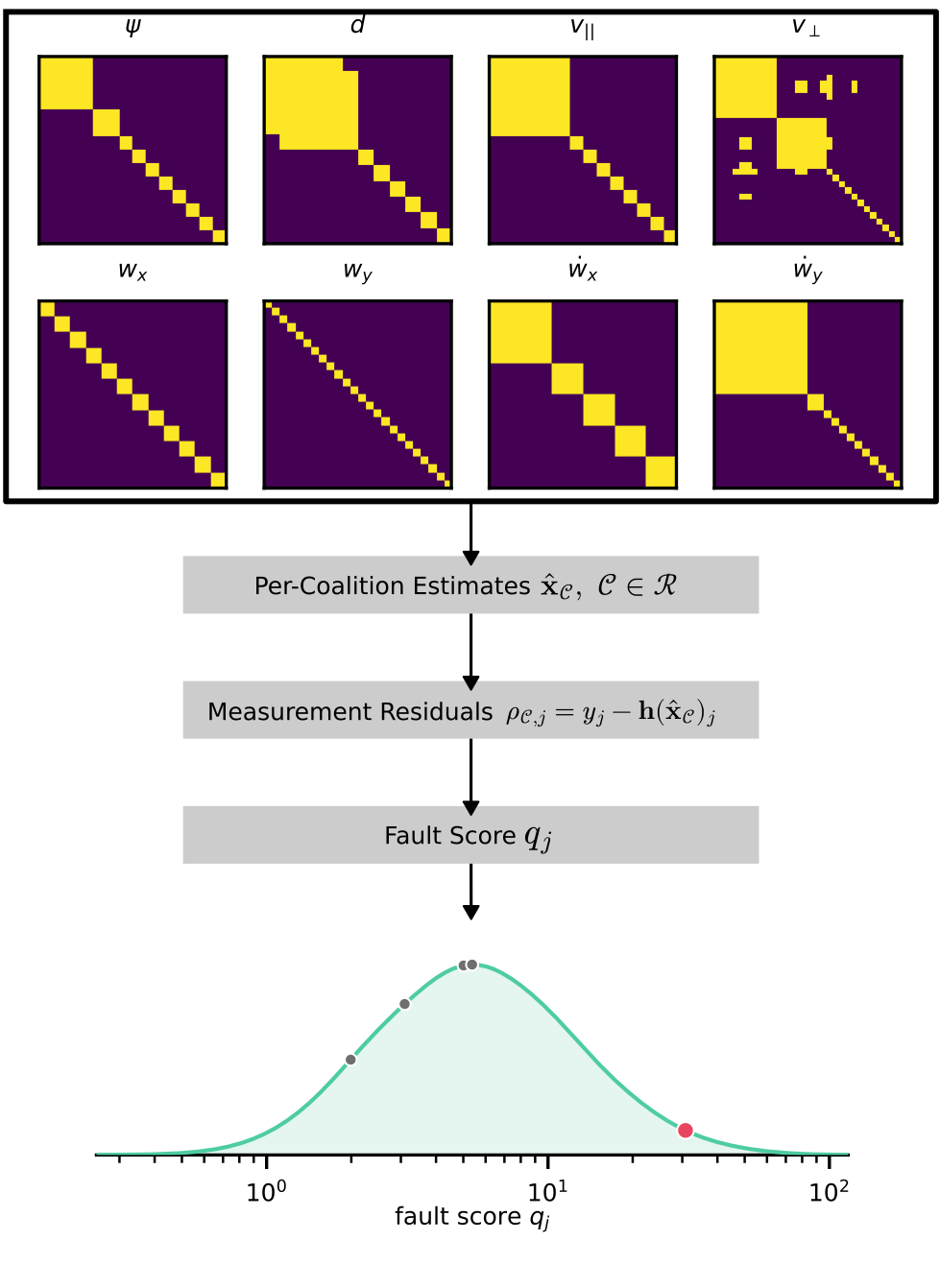}
\caption{Faulty sensor isolation pipeline. For each state variable, coalitions whose estimates agree form blocks in a binary agreement matrix (Top. Yellow indicates agreement, and rows are ordered largest-clique-first so the dominant agreement group appears in the upper left). We identify the largest clique of mutually agreeing coalitions for each state, and their union forms the retained set $\mathcal{R}$. Each retained coalition's state estimate is projected separately into measurement space through $\mathbf{h}$, giving one residual per sensor per coalition, $\rho_{\mathcal{C},j}$ (Equation~\ref{eq:residual}). The residuals are normalized by the covariance the filter reports for its own predicted measurement and averaged over time (Equation~\ref{eq:coalscore}), then combined across coalitions with a geometric mean to give the fault score $q_j$ (Equation~\ref{eq:faultscore}). (bottom) Scores for a single five-sensor scenario, a large gain fault on $a_{||}$, against the null distribution for that scenario. The faulty sensor (red) is displaced to the right.}
\label{fig:sensor_id}
\end{figure}

\subsection{Estimate Agreement and Sensor Fault Identification}

With the remaining state estimates, pairwise agreement between coalitions is evaluated. We define two states to be in agreement with one another by using the Cramér--Rao bound. The CRB provides a lower bound on the error variance of each state estimate, given as $\sigma^2$. If each state lies within the $3\sigma$ bound of the other's distribution, and the distributions are assumed normal, neither state can be rejected as a sample from the other's distribution at a significance level of 0.0027 (two-tailed). We therefore consider the two states indistinguishable.
For each state, an agreement matrix is constructed where each entry indicates whether a pair of sensor coalitions agrees. Reordering this matrix so that coalitions agreeing with themselves are grouped along the diagonal reveals a block structure of large and small agreement groups (Figure \ref{fig:sensor_id}).

We interpret the agreement matrix for each state as a graph where nodes are sensor coalitions and edges connect pairs that agree. The connected components of this graph form the distinct agreement groups seen along the diagonal. Drawing on the term from graph theory, we refer to these groups as ``cliques". For each state $i$ we identify the largest clique $\mathcal{K}_i$. If several cliques tie for largest, or when the largest contains only a single coalition, we exclude that state from further analysis. The union over all states,

$$\mathcal{R} = \bigcup_i \mathcal{K}_i,$$

gives the set of coalitions whose state estimates are consistent. The fault isolation takes place on this set.

Every coalition $\mathcal{C}$ in $\mathcal{R}$ has its own state estimate, $\hat{\mathbf{x}}_\mathcal{C}$. This estimate may be incomplete (indicated programmatically with a \texttt{NaN} value), for example, for states where no single largest coalition could be identified. The state estimate is then projected into measurement space through the system measurement function. This gives a residual, also known as the innovation, for each sensor:

\begin{equation}
    \hat{\mathbf{y}}_\mathcal{C}(t) = \mathbf{h}\big(\hat{\mathbf{x}}_\mathcal{C}(t),\,\mathbf{u}_t\big),
    \qquad
    \rho_{\mathcal{C},j}(t) = y_j(t) - \hat{y}_{\mathcal{C},j}(t).
    \label{eq:residual}
\end{equation}
Any sensors that depend on a state variable that could not be estimated are dropped from the analysis, and as discussed later, generally correspond to faulty sensors. 

Because each coalition within the largest clique is projected into measurement space, we get a value of $\rho$ for each sensor, and each coalition that contains that sensor, and also across time. 
Sensors may have very different scales and uncertainties, so the time varying residuals of each sensor in a coalition, $\rho_{\mathcal{C},j}(t)$, are normalized by the time varying uncertainty that each coalition's Kalman filter reports for its own predicted measurements, similar to how normalized innovation squared is calculated,
\begin{equation}
    n_{\mathcal{C},j}(t) = 
        \frac{\rho_{\mathcal{C},j}(t)^2}{\big[S_\mathcal{C}(t)\big]_{jj}},
    \label{eq:coalscore}
\end{equation}
where $S_{\mathcal{C}}(t)$ is the time varying innovation covariance matrix, defined as
\begin{equation}
    S_\mathcal{C}(t) = H_\mathcal{C}(t)\,P_\mathcal{C}(t)\,H_\mathcal{C}(t)^{\!\top},
                       + R_\mathcal{C}
    \label{eq:innovcov}
\end{equation}
where $P_\mathcal{C}(t)$ is the Kalman filter's error covariance, $H_\mathcal{C}(t) = \partial\mathbf{h}/\partial\mathbf{x}(t)$ is the measurement function linearized around $\hat{\mathbf{x}}_\mathcal{C}(t)$, and $R_{\mathcal{C}}$ is the measurement covariance matrix. Each of these terms is unique to the coalition. 

The result of these computations is that we have a normalized residual for each sensor, for each coalition that contains the sensor, and across time. Next we compress these normalized residuals across time by finding their time average,

\begin{equation}
    \bar{n}_{\mathcal{C},j} = \frac{1}{|T_\mathcal{C}|}\sum_{t\in T_\mathcal{C}}
        n_{\mathcal{C},j}(t),
    \label{eq:coalscore}
\end{equation}
where $T_\mathcal{C}$ indicates the time range we average over. Note that $n_{\mathcal{C},j}(t)$ is only computed for the time range for which states are observable, and have a consensus estimate. We exclude the first 5 time steps from this average to avoid settling behavior from the filter. 

We now have a single value (rather than a time series) of the normalized residual $\bar{n}_{\mathcal{C},j}$ for each sensor $j$, and for each coalition $\mathcal{C}$ that contains that sensor. Thus, there is a distribution of values of $\bar{n}_{\mathcal{C},j}$ for each sensor. We combine the values for each sensor across all coalitions that contain that sensor with a geometric mean to find a single fault score for each sensor, 
\begin{equation}
    q_j = \exp\!\left(\frac{1}{|\mathcal{R}_j|}
        \sum_{\mathcal{C}\in\mathcal{R}_j} \ln \bar{n}_{\mathcal{C},j}\right),
    \label{eq:faultscore}
\end{equation}
with $\mathcal{R}_j = \{\mathcal{C}\in\mathcal{R} : j \in \mathcal{C}\}$, and $|\mathcal{R}_j|$ indicates the size of the set $\mathcal{R}_j$. We use the geometric mean, rather than an arithmetic mean, as it is less influenced by large valued outliers. This helps prevent healthy sensors from being influenced by coalitions that also contain a faulty sensor. Meanwhile, faulty sensors that have large fault scores across all coalitions will receive a large value of $q_j$. 

At this point we have a single fault score for each sensor, $q_j$, which have all been normalized to their own scale and expected uncertainty. Thus, we can consider the values $q_j$ together to form a distribution. Healthy sensors should fall well within this distribution, whereas faulty sensors should fall outside some bound. 

\begin{figure*}[ht]
\centering
\includegraphics[width=\textwidth]{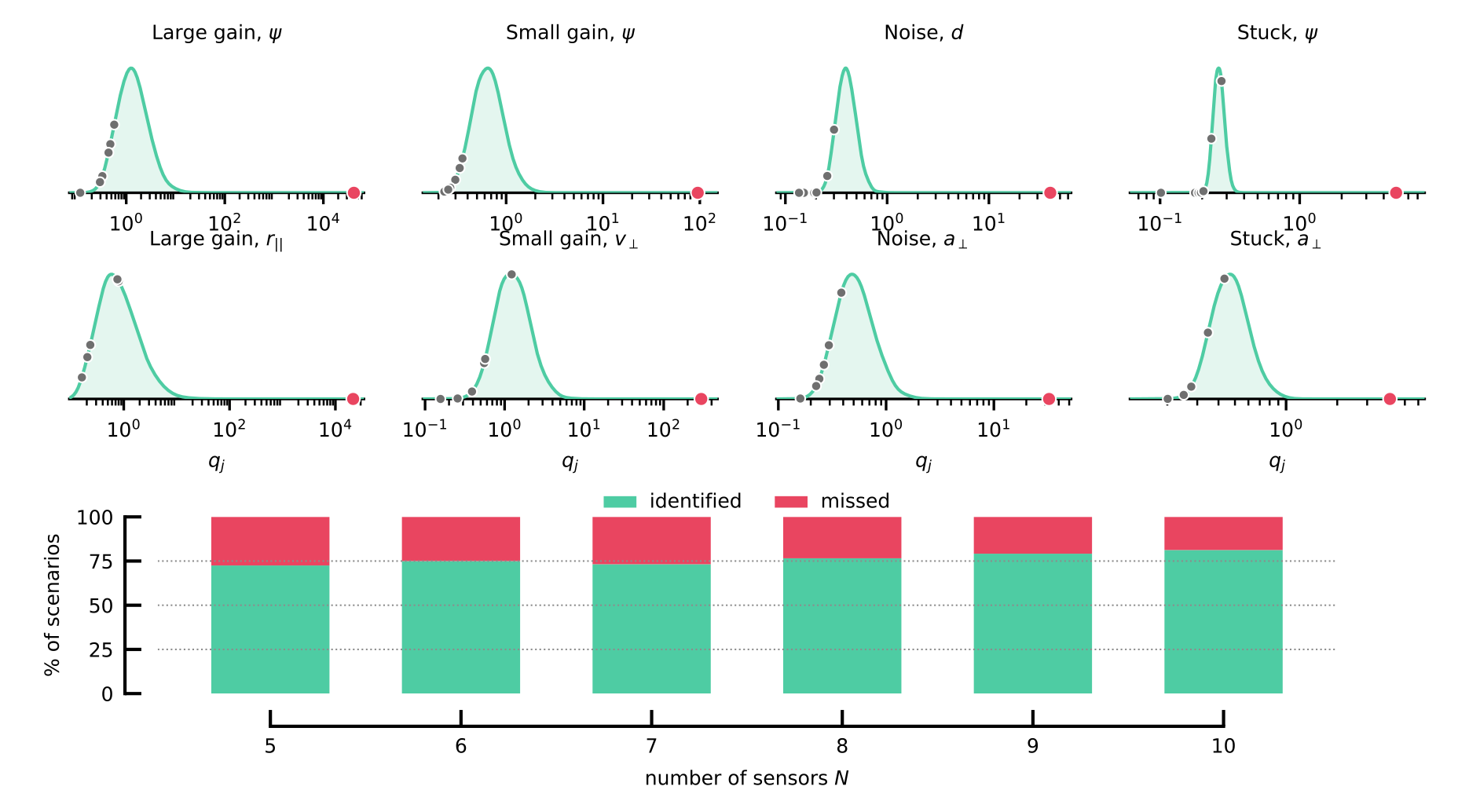}
\caption{Fault identification performance. (top) Fault scores $q_j$ for eight scenarios spanning four fault modes and sensor set sizes six through nine. In each panel the shaded region is the null distribution for that scenario. Every sensor is plotted as a point, with the faulty sensor in red and healthy sensors in grey. Note the logarithmic horizontal axis, and that each panel is scaled to its own data. (bottom) Identification outcome across all $360$ faulted scenarios by sensor count $N$. Green indicates the faulty sensor was correctly identified. Red indicates a healthy sensor was ranked first.
Performance rises from $72\%$ at five sensors to $81\%$ at ten.}
\label{fig:summary}
\end{figure*}

Since we consider cases with relatively few sensors (a minimum of 5), we construct an expectation for a healthy distribution by first bootstrapping values of $q_j$ by resampling from the set of coalitions. That is, for each bootstrap iteration, we randomly select, with replacement, coalitions from $\mathcal{R}_j$ and calculate a $q_j$. We ran 4000 bootstrap iterations. This bootstrapped distribution is shown as the shaded region in each panel of Figures~\ref{fig:sensor_id} and \ref{fig:summary}. Healthy sensors generally fall within the shaded region, whereas a faulty sensor is generally displaced to the right.

To choose which sensor, if any, is fault, we take the following approach. We determine the separation between the two highest fault scores, and declare the top-ranked sensor ($q_{(1)}$) \textbf{FAULTY} if it is more than 1.5 times greater than the fault score of the second ranked sensor. That is, if $q_{(1)}/q_{(2)} > 1.5$ then the sensor corresponding to $q_{(1)}$ is declared \textbf{FAULTY}. Identifying the fault as the largest test statistic follows standard data-snooping practice \cite{baarda1968}, and requiring separation from the next candidate reflects the separability conditions studied for competing outlier hypotheses \cite{rofatto2018}, which govern whether a fault can be confidently attributed to one observation rather than another. This approach only identifies at most one faulty sensor, but could be iterated to check for additional faulty sensors, though we did not test this.  

\section{Results}\label{sec:results}

To test the capabilities of this method in detail, we tested the analysis framework on several situations. We incrementally increase the number of sensors, starting with the 5 described earlier and gradually building up to 10 , with the full measurement vector being:

 \begin{equation}
    \mathbf{h}(\mathbf{x},\mathbf{u}) = 
    [\psi, \ \ 
    r_{||}, \ \
    r_{\bot}, \ \
    a_{||}, \ \
    a_{\bot}, \ \
    v_{||}, \ \
    v_\bot, \ \
    g, \ \
    z, \ \
    \dot{\psi}],^T
 \end{equation}
 where $v_{||}$ and $v_{\bot}$ are body-frame velocity sensors, $g$ is a ground speed sensor, $z$ is an altimeter, and $\dot{\psi}$ is an angular rate of rotation measurement. 

Starting with the original set of 5 sensors, each sensor is faulted in turn using each of the fault modes described in Section~\ref{sec:setup}, yielding 40 test cases for the 5-sensor configuration. One new sensor is then added to the measurement vector and the process repeats across all sensors and fault modes. This continues through the 10-sensor configuration, resulting in 360 test cases with 35 fault free runs. Figure~\ref{fig:summary}(top) shows sensor diagnosis distributions for several representative cases. Figure~\ref{fig:summary}(bottom) summarizes the outcome across all fault scenarios for increasing numbers of sensors.

Across all fault scenarios and all sensor combinations, the faulty sensor is correctly identified $77\%$ of the time, rising from $72\%$ with five sensors to $81\%$ with ten. Furthermore, in the 35 fault free scenarios, the pipeline never declares any sensor faulty. Performance can vary across the different fault modes. For example, dropout and noise faults are correctly identified $100\%$ of the time with gain faults close behind at $97\%$. Performance drops for constant value and drifting faults at $82\%$ and $75\%$ respectively. Where this pipeline struggles the most by far is with constant offset faults, only identifying them $36\%$ of the time. The reason is that a constant offset can be absorbed into the state estimate. The filter shifts its state estimate to match the offset, so after a brief transient the residual returns to normal. Scaling a measurement, freezing it, or adding noise cannot be hidden this way.

Offset faults are also where additional sensors help the most. Identification of offset faults rises from $10\%$ with five sensors to $55\%$ with ten, a far steeper improvement than any other mode. Among individual sensors, the apparent-airflow measurements $a_{||}$ and $a_{\bot}$ are the most difficult, each identified in $60\%$ of cases. The optic-flow measurements are the easiest, with $r_{\bot}$ identified in $98\%$ of cases.

\section{Discussion}\label{sec:discussion}

Identifying faulty sensors from a set of heterogeneous groups of sensors remains an open area of research. The key contribution of this paper is to use many unique subsets of sensors to construct a large ensemble of state estimates, which are then filtered by the Cramér--Rao bound to retain those likely to be accurate. The resulting agreement matrices identify the coalitions whose estimates are mutually consistent, and each of those is projected individually back into measurement space for comparison against the observed measurements. Rather than calculate a total mahalanobis distance for the measurement set, we evaluate each measurement individually, allowing us to pinpoint which measurement(s) are most likely to be faulty. Our approach works best as the number of sensors grows larger, approaching an $81\%$  chance of correctly identifying a faulty sensor given 10 sensors and a system with 8 states. 

Scaling is a clear limitation of the method presented here. The state estimation step requires $2^m - 1$ filter runs for $m$ sensors, so the 31 coalitions of the five-sensor case become 1023 at ten sensors. reducing this computational cost is also a natural next step. Restricting coalitions to a minimum or maximum size or selecting coalitions to maximize sensor contributions before state estimation could provide performance gains. How much analytical information one coalition of sensors has compared to another and how to select them still remains an open question.  

Ultimately, the results presented here show that faulty sensor isolation does not require homogeneous sensor sets or machine learning approaches. By leveraging a data driven approach across heterogeneous sensor coalitions, the framework identifies faulty sensors from the natural disagreement they introduce into the ensemble of state estimates. As sensor count increases, so does the richness of the redundancy, and with it, detection performance. This suggests a path toward UAV systems that are robust to sensor faults while respecting strict SWAP constraints by including a diversity of and lightweight sensors none of which duplicate the measurement modality of another. The coupling of the sensors through shared dynamics make this cross checking possible and allows this framework to avoid hardware redundancy.

\bibliography{references} 
\bibliographystyle{ieeetr}

\end{document}